\documentclass[letterpaper]{article} % DO NOT CHANGE THIS
\usepackage{aaai2027}  % DO NOT CHANGE THIS
\usepackage[hyphens]{url}  % DO NOT CHANGE THIS
\usepackage{graphicx} % DO NOT CHANGE THIS
\usepackage{natbib}  % DO NOT CHANGE THIS AND DO NOT ADD ANY OPTIONS TO IT
\usepackage{caption} % DO NOT CHANGE THIS AND DO NOT ADD ANY OPTIONS TO IT
\usepackage{algorithm}
\usepackage{algorithmic}

\usepackage{newfloat}
\usepackage{listings}
\DeclareCaptionStyle{ruled}{labelfont=normalfont,labelsep=colon,strut=off} % DO NOT CHANGE THIS
\floatstyle{ruled}
\newfloat{listing}{tb}{lst}{}
\floatname{listing}{Listing}

\usepackage{booktabs}

\usepackage{booktabs}
\usepackage{times}
\usepackage{latexsym}
\usepackage{amsmath,amsthm}
\usepackage{amsfonts,amssymb}
\usepackage{booktabs,multirow,makecell}

\usepackage[most]{tcolorbox}
\tcbuselibrary{listings,breakable}
\usepackage{xcolor}
\usepackage{upquote}        % better quotes in monospace text

\usepackage{graphicx}
\usepackage{enumitem}
\usepackage{xspace}
\newcommand{\ourmethod}{\textsc{Disc}\xspace}

\title{Retrieval-Optimal is not Knowledge-Optimal: Disentangled Agentic Search with Confidence Shaping}

\author{
    Youchao Zhou\textsuperscript{\rm 1}\footnote{This work was done during an internship at SMU},
    Heyan Huang\textsuperscript{\rm 1},
    Shumin Shi\textsuperscript{\rm 1}\corresponding,
    Shuanghong Huang\textsuperscript{\rm 1},
    Xinglin Wang\textsuperscript{\rm 1},
    Rong-Cheng Tu\textsuperscript{\rm 2},
    Lizi Liao\textsuperscript{\rm 3},
    Yang Deng\textsuperscript{\rm 3}
}
\affiliations {
    \textsuperscript{\rm 1}School of Computer Science and Technology, Beijing Institute of Technology\\
    \textsuperscript{\rm 2}Colledge of Computing and Data Science, Nanyang Technological University\\
    \textsuperscript{\rm 3}School of Computing and Information Systems, Singapore Management University\\
    \{yczhou, hhy63, bjssm, shuanghong, wangxinglin\} @bit.edu.cn, rongcheng.tu@ntu.edu.sg, \{lzliao, ydeng\}@smu.edu.sg
}

\begin{document}

\maketitle

\begin{abstract}
Agentic retrieval-augmented generation trains large language models to act as search agents that iteratively decide when and what to retrieve. These agents must operate with imperfect retrieval systems. 
A knowledge-optimal trajectory, whose subqueries follow a logically sound decomposition plan, may fail to retrieve the evidence needed to answer the question. In contrast, a retrieval-optimal trajectory may rely on seemingly tangential subqueries to obtain the necessary evidence. Existing methods typically train a single interaction policy that couples subquery generation with evidence reasoning. However, this coupling makes it difficult to adapt subquery generation to retriever-specific behavior without interfering with knowledge-conditioned reasoning. The model may fall back on its internal parametric knowledge rather than grounding its answers in the retrieved evidence. Our goal is to preserve the model’s knowledge-based reasoning ability while enabling retrieval-adapted generation. Therefore, we propose \ourmethod, a disentangled agentic retrieval framework that separates retrieval planning from knowledge-conditioned reasoning through two complementary policies. The retrieval policy adapts to retriever interaction patterns, while the knowledge policy determines whether the accumulated evidence is sufficient to answer the question. We jointly train the two policies with reinforcement learning in an explore--shape loop, in which the knowledge policy's confidence gain guides the retrieval policy toward evidence-enriching subqueries. 
Across four multi-hop question-answering benchmarks, \ourmethod outperforms recent agentic retrieval systems. Moreover, the critic learned by the knowledge policy serves as a knowledge-state estimator, enabling more reliable refusal decisions.

\end{abstract}

\begin{links}
    \link{Code \& Logs}{https://github.com/zuochao912/Disc}
    % \link{Extended version}{https://aaai.org/example/extended-version}
\end{links}

\section{Introduction}

Agentic retrieval-augmented generation (RAG) extends large language models (LLMs) from passive retrieval users to active search agents that iteratively decide when and what to retrieve from external knowledge sources \cite{2024-acl-dragin,2025-colm-searchR1}. 
An ideal problem-solving process comprises two components: a knowledge-gap-guided subquery generation process and a knowledge-based reasoning process. The ideal process would logically decompose the original question based on the model’s knowledge gaps and retrieve the relevant knowledge needed to fill those gaps. We refer to these plans as \emph{knowledge-optimal} ones. To approximate this ideal problem-solving process, existing outcome \cite{2025-colm-searchR1} and process reward models \cite{2026-iclr-infogain,2025-emnlp-stepsearch} focus primarily on assigning credit to intermediate retrieval effectiveness. Under their optimization objectives, models learn the retrieval plans that effectively elicit useful evidence from a particular retriever; we refer to these plans as \emph{retrieval-optimal} ones. 

\begin{figure}[t]
  \centering
  \includegraphics[width=0.9\linewidth]{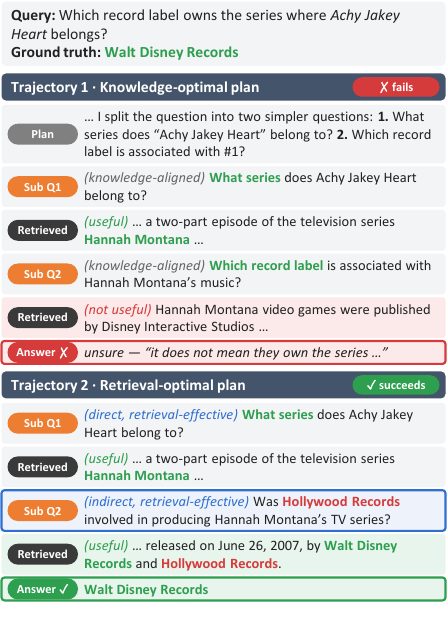}
  \caption{Two agentic RAG trajectories on a MuSiQue query. Under a faithful but imperfect retriever, a logically aligned decomposition fails to retrieve the target evidence (Trajectory 1), whereas indirect, retrieval-adaptive subqueries successfully recover it (Trajectory 2). Existing methods may absorb such retrieval-specific detours into the knowledge-conditioned reasoning, potentially interfering with the evidence grounding ability.}
  \label{fig: motivation}
\end{figure}

Due to imperfections in the retrieval model and the underlying corpus, a knowledge-optimal plan may not necessarily retrieve the knowledge it requires in practice. Conversely, as illustrated in Figure~\ref{fig: motivation}, a retrieval-optimal plan may arrive at the correct answer through subqueries that do not fully align with the model’s knowledge gaps. Optimizing models to learn retrieval-optimal plans, existing methods allow the process of subquery generation to interfere with the model’s knowledge-based reasoning process. However, existing studies generally overlook the potential adverse effects of retrieval-adapted generation on knowledge-based reasoning.

Most existing agentic retrieval methods \cite{2025-colm-searchR1,2026-iclr-infogain,2025-emnlp-stepsearch} use a unified policy for both retriever interaction and evidence-based reasoning. Under outcome or process reward supervision, retriever-effective detours are reinforced within the same policy that decides what to retrieve and interprets the retrieved evidence. This entangles retrieval adaptation with knowledge-conditioned reasoning, obscuring whether failures arise from inaccurate subquery generation or insufficient external knowledge. Specifically, the agent may fall back on its internal parametric knowledge rather than grounding its answers in the retrieved evidence.
More importantly, prior work largely overlooks the guiding role of the model’s own knowledge state during training, despite recent evidence that language model confidence can serve as an effective proxy for knowledge adequacy \cite{2025-acl-LLMknBoundSurvey,2026-aaai-ragUeRefusal}.

\begin{figure*}[t!]
  \centering
\includegraphics[width=0.7\linewidth]{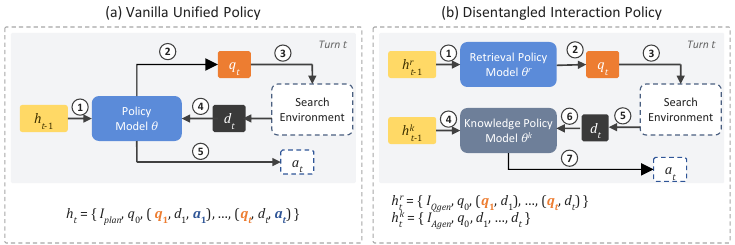}
  \caption{Vanilla unified policy (a) vs. our disentangled interaction policy (b). The vanilla unified policy interleaves thinking, subquery generation, and answering within a single trajectory $h_t$. In contrast, \ourmethod maintains two interaction histories: the retrieval branch $h^r_t$ carries planning and subquery generation, while the answer branch $h^k_t$ is conditioned solely on accumulated retrieval contexts.}
  \label{fig: disc_policy}
\end{figure*}
% We instruct the retrieval policy to generate diverse retrieval-oriented subqueries without complex planning.

Our goal is to preserve the model’s knowledge-based reasoning ability while enabling retrieval-adapted generation. We argue that agentic retrieval should explicitly disentangle the modeling of \emph{retrieval planning} from \emph{knowledge-conditioned reasoning}.
Building on this perspective, we propose \ourmethod, a \textbf{Dis}entangled agentic retrieval framework with \textbf{c}onfidence shaping. As shown in Figure~\ref{fig: disc_policy}(b), \ourmethod decomposes agentic retrieval into two complementary policies: a \emph{retrieval policy} which adapts to retrieval-specific behaviors, and a \emph{knowledge policy} that is conditioned only on the accumulated retrieved evidence. By excluding query-planning traces from the knowledge policy, \ourmethod provides a cleaner knowledge-conditioned state for evaluating retrieval outcomes. Rather than optimizing confidence directly as a reward, which destabilizes training and induces reward collapse \cite{2026-iclr-rlvr}, \ourmethod treats confidence as a reward-shaping signal \cite{1999-icml-vanillaShaping,2020-nips-newpbrs} for evaluating whether retrieved evidence sufficiently supports answer generation. The two policies thereby form an explore-shape loop: the retrieval policy explores candidate subqueries to probe an imperfect retrieval system, while the knowledge policy's confidence gain provides a dense proxy for evidence utility toward evidence-enriching trajectories.

Our contributions are as follows:
\begin{itemize}[leftmargin=*]
    \item We identify a mismatch between knowledge-aligned planning and retriever-effective interaction under imperfect retrieval systems. We empirically show that entanglement of retriever adaptation with knowledge-conditioned reasoning can weaken the faithful use of retrieved evidence.
    \item  We propose \ourmethod, a disentangled agentic retrieval framework in which a retrieval policy explores retriever-adaptive subqueries and a knowledge policy provides a confidence-based shaping signal over accumulated evidence.
    \item We validate \ourmethod on four multi-hop QA benchmarks. In addition to strong task performance, we show that the knowledge-policy critic can serve as a knowledge-state estimator for more reliable refusal.
\end{itemize}

\section{Related work}

\paragraph{Agentic RAG}
Real-world tasks such as multi-hop QA require information needs that unfold across steps, motivating agentic RAG, where LLMs actively decide when and what to retrieve \cite{2024-www-searchInchain,2025-colm-searchR1}, broadly split into prompt-based and training-based methods.
Prompt-based methods estimate the model’s knowledge state or retrieval utility to guide retrieval: \citet{2024-acl-dragin} trigger retrieval from confidence over low-confidence contexts, and \citet{2025-SIGIR-rearter} use MCTS rollouts to train process reward models (PRMs) for retrieval planning.
Training-based methods instead optimize retrieval via reinforcement learning (RL): Search-R1 \cite{2025-colm-searchR1} applies outcome-level RL with exact-match rewards, while later works add process supervision based on sub-query redundancy \cite{2025-emnlp-stepsearch}, answer-aware information gain \cite{2026-iclr-infogain}, or MCTS-derived PRMs \cite{2026-nips-MCTSprm}.
However, these methods optimize retrieval trajectories toward final-answer performance, without modeling the LLM’s internal knowledge state under an imperfect retrieval system.

\paragraph{Knowledge State Estimation}
Knowledge state estimation is central to deciding when and what to retrieve \cite{2025-acl-LLMknBoundSurvey,2025-sigir-LLMknBoundTutorial}, and existing methods largely rely on confidence estimation (CE) from internal representations or generation behaviors \cite{2024-nips-benchmarkingUq,2025-tacl-lm-polygraph}. In retrieval-augmented settings, CE is substantially harder due to the interaction between self-generated reasoning and external evidence \cite{2025-acl-dynamicRAGUe}. Prior studies investigate CE for both single-hop \cite{2026-aaai-ragUeRefusal} and multi-hop retrieval settings \cite{2025-acl-dynamicRAGUe}, while recent works further model uncertainty transitions in multi-step agentic retrieval \cite{2026-arxiv-agenticUQ,2026-ACL_findings-CEMultiturn}. Yet \citet{2026-acl-agentUQChallenge} note that reliable uncertainty estimation for agentic retrieval remains open. We instead disentangle retrieval interaction from knowledge-conditioned reasoning, giving a cleaner foundation for CE.

\paragraph{Confidence-Driven Training}
Confidence signals increasingly guide model optimization and exploration \cite{2020-aaai-uEtrainingSurvey,2025-acl-ualign}. Recent reinforcement learning with intrinsic rewards (RLIR) approaches use confidence or uncertainty directly as rewards for reasoning and search \cite{2026-aaai-reasoningEntropy,2026-iclr-intuitor,2026-iclr-infogain}, but directly optimizing such rewards tends to destabilize training and collapse over time \cite{2026-iclr-rlvr}. We instead use confidence as a reward-shaping signal over the disentangled knowledge policy, enabling more stable process supervision.

\section{Methodology}

\begin{figure*}[t]
  \centering
  \scalebox{0.8}{
  \includegraphics[width=\linewidth,keepaspectratio]{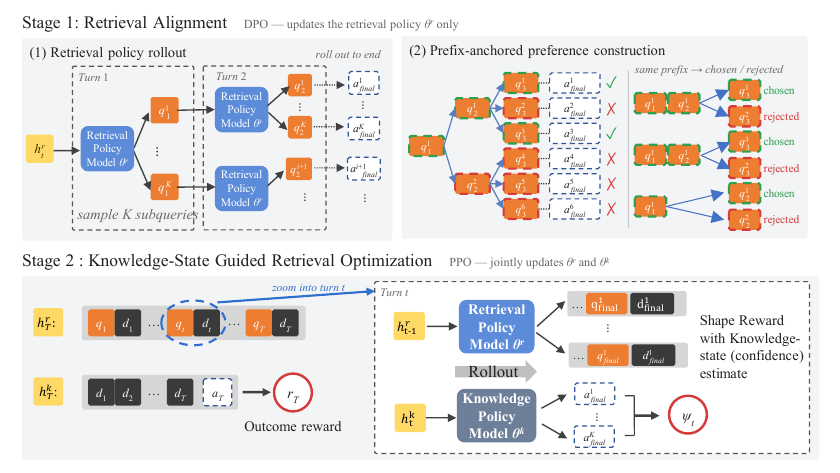}
  }
  \caption{Overview of the two-stage \ourmethod framework. Stage 1 addresses the cold-start problem of agentic retrieval training; Stage 2 uses the knowledge policy to shape the retrieval policy's reward. We implement the two stages using DPO and PPO, respectively.}
  
  \label{fig: method framework}
\end{figure*}

As illustrated in Figure~\ref{fig: method framework}, we propose \ourmethod, a two-stage training framework for disentangled agentic retrieval. Across all stages, \ourmethod maintains a disentangled interaction structure of two complementary policies: a \emph{retrieval policy} that generates retrieval actions, and a \emph{knowledge policy} that evaluates whether the accumulated evidence suffices for answering. 
% Stage 1 (\S\ref{sec:stage1}) performs rejection-sampled SFT to ground basic interaction behaviors and formatting; 
Stage 1 addresses cold-start exploration via prefix-anchored preference learning, aligning the retrieval policy with retriever-compatible query distributions before online RL; and Stage 2 introduces confidence-based reward shaping to optimize knowledge-state-aware retrieval through RL.
Stage 1 updates only the retrieval policy $\pi_{\theta^r}$
via DPO, while keeping the knowledge policy fixed. Stage 2 jointly optimizes both policies via PPO with role-specific rewards and critics.
 
\subsection{Disentangled Interaction Policy}
\label{sec:DiscPolicy}

Unlike the unified policy of prior work \cite{2025-colm-searchR1,2025-emnlp-stepsearch,2025-nips-GIGPO}, which couples subquery generation with evidence interpretation in a single trajectory, we disentangle the interaction into two complementary policies: a \emph{retrieval policy} for retriever-effective planning and a \emph{knowledge policy} for knowledge-state reasoning.

\paragraph{Retrieval Policy.}
At step $t$, the retrieval policy generates retrieval actions (subqueries) conditioned only on the retrieval interaction history:
$$h_t^r=(I_{Qgen},q_0,(q_1,d_1),...,(q_t,d_t)),$$
where $I_{Qgen}$ is the retrieval-policy instruction, $q_0$ is the original question, $q_t$ is the generated subquery, and $d_t$ is the retrieved evidence. Rather than generating long reasoning traces before retrieval, $I_{Qgen}$ instructs the policy model to directly generate diverse retrieval-oriented subqueries from different perspectives. This encourages diverse exploration while avoiding commitment to a decisive decomposition plan. Then the subquery $q_t$ is sent to the retriever to obtain documents $d_t$ at turn $t$.

\paragraph{Knowledge Policy.}
At step $t$, the knowledge policy generates answers conditioned only on the accumulated retrieved evidence to give a response $a_t$:
$$h_t^k = (I_{Agen}, q_0, d_1, \ldots, d_t),$$
where $I_{Agen}$ is the knowledge-policy instruction. We instruct the model to output a response $a_t$ that contains either a substantive answer or a refusal (implemented as the control string \texttt{unsure}). Then we decide a termination decision $\sigma_t$ that triggers further retrieval:
\begin{equation}
\mbox{\small$\displaystyle
\sigma_t = \begin{cases}
\texttt{retrieve} &  g(a_t) = \texttt{unsure} \land  t<T \\
\texttt{terminate} &   g(a_t) \neq \texttt{unsure} \lor  t=T
\end{cases}\label{eq:subanswer}
$}
\end{equation}
where $T$ is the maximum turn and $g(\cdot)$ is the parsing function to extract a substantive answer or refusal.
This disentanglement yields two benefits. First, it isolates knowledge-state from explicit query-planning traces for more reliable confidence estimation \cite{2026-acl-agentUQChallenge}. Second, it reduces optimization interference between query planning and evidence-based answer reasoning, thereby avoiding the accumulation of conflicting local reasoning decisions in a unified trajectory.

% \subsection{Stage 1: Interaction Grounding} 
% \label{sec:stage1}

% The first stage grounds the disentangled policy in basic retrieval and answer-generation behaviors under the disentangled interaction format. We sample candidate trajectories using $\pi_{\theta^r}$ and $\pi_{\theta^k}$. We retain only those producing correct final answers following findings \cite{2024-EMNLP-ftNewkn} that training on incorrect trajectories amplifies hallucinations. The two policies are trained with separate parameters. For the retrieval policy $\pi_{\theta^r}$:
% $$
% \mathcal{L}_{SFT}(\theta^r)=-E_{(x_q,y_q) \sim D_{\theta}}[logP_{\pi_{\theta^r}}(y_q|x_q)],
% $$
% where $x_q$ denotes the retrieval-policy history $h_t^r$, and $y_q$ denotes the selected retrieval query. For the knowledge policy $\pi_{\theta^k}$:
% $$
% \mathcal{L}_{SFT}(\theta^k)=-E_{(x_k,y_k) \sim D_{\theta}}[logP_{\pi_{\theta^k}}(y_a|x_a)],
% $$
% where $x_k$ denotes the knowledge-policy history $h_t^k$, and $y_k$ denotes the generated answer. We mask the retrieval context and supervise only the query and answer tokens.

\subsection{Stage 1: Retrieval Alignment}
\label{sec:stage1}
Applying online RL directly is often ineffective: under imperfect retrieval, logically reasonable queries may still fail to retrieve useful evidence, leaving early RL with sparse rewards and a hard credit-assignment problem across long trajectories. We therefore introduce retrieval alignment to \emph{warm-start} the retrieval policy. The idea is to localize preference supervision to retrieval decisions under retrieval histories. 
We first collect retrieval prefixes $h^r_t$ from rollout trajectories. For each prefix, we sample $K$ candidate retrieval actions 
$$
q_t^{k} \sim \pi_{\theta^r}(\cdot|h^r_{t-1}) \quad k=1,2,...,K.
$$
Starting from each candidate action, we independently roll out the policy to termination. We label $q^k_t$ as chosen if its continuation reaches the correct final answer and as rejected otherwise. Preference pairs are constructed only between candidate actions branching from the same prefix. We repeat this prefix-sharing procedure across retrieval turns, yielding step-level preference pairs anchored at different interaction histories. We optimize these prefix-anchored preferences using the DPO \cite{2023-NIPS-DPO} algorithm.
 
\begin{equation}
\mbox{\small$\displaystyle
\begin{aligned}
\mathcal{L}_{\text{DPO}}(\theta^r) = -\mathbb{E}_{(x,y_w,y_l)\sim\mathcal{D}} \Big[&\log\sigma \Big( \beta \log \tfrac{\pi_{\theta^r}(y_w|x)}{\pi_{\text{ref}}(y_w|x)}
\\ 
& 
- \beta \log \tfrac{\pi_{\theta^r}(y_l|x)}{\pi_{\text{ref}}(y_l|x)} \Big) \Big],
\end{aligned}
$}
\end{equation}
where $x=h_{t-1}^r$ is the prefix-anchored retrieval history, and $y_w$ and $y_l$ denote the chosen and rejected retrieval actions, respectively, $\pi_{\text{ref}}$ is a frozen copy of the retrieval policy before Stage 1 optimization. We retain only format-valid candidate continuations and construct preference pairs when candidates branching from the same prefix exhibit different correctness outcomes; prefixes with no such contrast are discarded.

\subsection{Stage 2: Knowledge-State Guided Retrieval Optimization}
\label{sec:stage2}

This stage optimizes the disentangled policy via RL with confidence-based reward shaping. Confidence estimated from knowledge-policy rollouts provides a dense signal of whether the accumulated evidence supports a stable answer. Since directly optimizing confidence as a reward induces overconfidence and destabilizes training \cite{2026-iclr-rlvr}, we use it as a shaping signal rather than a direct target. In particular, confidence shaping directly supervises only the retrieval policy, while the knowledge policy is optimized using exact-match outcome rewards.

% Table generated by Excel2LaTeX from sheet 'Main results'
\begin{table*}[t]
\small
  \centering
  \scalebox{0.9}{
    \begin{tabular}{lcccccccc}
    \toprule
    \multirow{2}[4]{*}{Method} & \multicolumn{2}{c}{HotpotQA} & \multicolumn{2}{c}{2Wiki} & \multicolumn{2}{c}{MuSiQue} & \multicolumn{2}{c}{Bamboogle} \\
\cmidrule{2-9}          & EM    & F1    & EM    & F1    & EM    & F1    & EM    & F1 \\
    \midrule
    \multicolumn{9}{l}{\textit{Prompt-Based Method}} \\
    Direct Generation & 18.7  & 29.1  & \underline{24.6}  & 31.2  & 2.7   & 8.3   & 12.3  & 24.2 \\
    IRCoT \citep{2023-acl-IRCOT} & 14.1  & 23.2  & 14.2  & 24.1  & \underline{7.2}   & \underline{15.9}  & 21.6  & 31.9 \\
    RAG \citep{2020-nips-vanillaRAG}  & \underline{28.7}  & \underline{39.1}  & 23.1  & \underline{32.6}  & 6.1   & 14.2  & 21.4  & 31.6 \\
    Search-O1 \citep{2025-emnlp-searcho1} & 19.3  & 28.8  & 18.1  & 28.9  & 5.3   & 12.7  & \underline{30.2}  & \textbf{42.7} \\
    Disentangled Interaction Policy & \textbf{33.6} & \textbf{45.5} & \textbf{29.6} & \textbf{37.4} & \textbf{8.4} & \textbf{17.2} & \textbf{31.2} & \underline{41.1} \\
    \midrule
    \multicolumn{9}{l}{\textit{Training-Based Method}} \\
    Search-R1 $^\dagger$ \citep{2025-colm-searchR1} & \underline{38.7}  & 49.8  & 35.6  & 39.8  & 16.3  & 24.6  & 39.6  & 49.4 \\
    DeepResearcher (local) \citep{2025-emnlp-deepresearcher} & -     & 45.4  & -     & 36.3  & -     & 22.7  & -     & 48.7 \\
    StepSearch  \citep{2025-emnlp-stepsearch} & 38.0  & 49.3  & \underline{38.5}  & \underline{45.0}  & \underline{21.6}  & \underline{30.4}  & \underline{46.7}  & 57.3 \\
    GiGPO \citep{2025-nips-GIGPO} & -     & \underline{50.6}  & -     & 43.6  & -     & 25.6  & -     & \underline{58.9} \\
    \midrule
    \textbf{\ourmethod} & \textbf{42.8} & \textbf{55.8} & \textbf{43.2} & \textbf{52.5} & \textbf{25.3} & \textbf{34.9} & \textbf{53.5} & \textbf{64.2} \\
    \bottomrule
    \end{tabular}%
}
  \caption{Overall performance on four multi-hop QA benchmarks. The best result in each group is shown in \textbf{bold} and the second best is marked with \underline{underline}. Results for prompting-based baselines are taken from StepSearch \cite{2025-emnlp-stepsearch}. Training-based baselines marked with $\dagger$ are reproduced and evaluated by us, the others are from their original papers. “-” denotes numbers not reported in the source.}
  \label{tab: main}%
\end{table*}%

% Table generated by Excel2LaTeX from sheet 'transfer experiment'
\begin{table}[t]
  \centering
  \scalebox{0.7}{
    \begin{tabular}{rlrrrrrrrr}
    \toprule
    \multicolumn{1}{c}{\multirow{2}[4]{*}{Method}} & \multicolumn{1}{c}{\multirow{2}[4]{*}{Retriever}} & \multicolumn{2}{c}{HotpotQA} & \multicolumn{2}{c}{2Wiki} & \multicolumn{2}{c}{MuSiQue} & \multicolumn{2}{c}{Bamboogle} \\
\cmidrule{3-10}          &       & \multicolumn{1}{l}{EM} & \multicolumn{1}{l}{F1} & \multicolumn{1}{l}{EM} & \multicolumn{1}{l}{F1} & \multicolumn{1}{l}{EM} & \multicolumn{1}{l}{F1} & \multicolumn{1}{l}{EM} & \multicolumn{1}{l}{F1} \\
    \midrule
          & E5    & 38.7  & 49.8  & 35.6  & 39.8  & 16.3  & 24.6  & 39.6  & 49.4 \\
    \multicolumn{1}{l}{Search-R1} & BM25  & 30.3  & 43.1  & 23.8  & 31.5  & 13.8  & 19.8  & 30.0    & 36.8 \\
          & $\Delta$ & 8.4   & 6.7   & 11.8  & 8.3   & 2.5   & 4.8   & 9.6   & 12.6 \\
    \midrule
          & E5    & 42.8  & 55.8  & 43.2  & 52.5  & 25.3  & 34.9  & 53.5  & 64.2 \\
    \multicolumn{1}{l}{\ourmethod} & BM25  & 33.0   & 47.7  & 28.8  & 40.3  & 18.4  & 25.4  & 40.7  & 47.1 \\
          & $\Delta$ & 9.8   & 8.1   & 14.4  & 12.2  & 6.9   & 9.5   & 12.8  & 17.1 \\
    \bottomrule
    \end{tabular}%
    }
\caption{Cross-retriever evaluation. The model is trained with E5 as the retriever and evaluated using either E5 or BM25 at test time. $\Delta$ denotes the performance difference between the two test-time retrievers.}
  \label{tab:cross-retriever}%
\end{table}%

\paragraph{MDP Formulation.}
Following prior work \cite{2025-emnlp-deepresearcher,2026-iclr-deeprag}, we formulate agentic retrieval as a Markov Decision Process (MDP). At interaction turn $t$, the state is $s_{t-1}=(h^r_{t-1},h^k_{t-1})$. The retrieval policy $\pi_{\theta^r}$ generates a subquery $q_t \sim \pi_{\theta^r}(\cdot|h^r_{t-1})$. The retrieval system $\mathcal{R}$ returns evidence $d_t \sim \mathcal{R}(\cdot | q_t)$, and the retrieval-state and knowledge-state histories are updated as:
\begin{equation}
\mbox{\small$\displaystyle
h_{t}^r = h_{t-1}^r \cup \{q_t, d_t\},
\qquad
h_{t}^k = h_{t-1}^k \cup \{d_t\}.
$}
\end{equation}
Then the knowledge policy $\pi_{\theta^k}$ generates a response $a_t \sim \pi_{\theta^k}(\cdot|h^k_t)$ and a termination decision ($\sigma_t$ in Eq.\ref{eq:subanswer}). 

% Accordingly, the disentangled interaction policy factorizes as:
% \begin{equation}
% \mbox{\small$\displaystyle
% \pi_{\theta}(a_t|h_t) =
% \pi_{\theta^r}(q_t|h_t^r)
% \cdot
% \pi_{\theta^k}(y_t|h_t^k),
% $}
% \end{equation}
% where $a_t=(q_t,y_t)$ denotes the joint action.

\paragraph{Confidence-based Reward Shaping.}
We first define the base reward without confidence shaping:
\begin{equation}
\mbox{\small$\displaystyle
r_t =
\begin{cases}
-\max_{j<t} \text{ROUGE-L}(q_t,q_j)
% -\text{ROUGE}(q_t,{q_{<t}}),
&
\sigma_t \neq \texttt{terminate}
\\
\text{EM}(a_t,y^*),
&
\sigma_t = \texttt{terminate}
\end{cases}
\label{eq:base-reward}
$}
\end{equation}
where $y^*$ is the ground truth answer. The intermediate reward penalizes redundant retrieval queries \cite{2025-emnlp-stepsearch} to encourage diverse retrieval exploration, while the terminal reward evaluates final-answer correctness using exact match. 
We then shape the retrieval policy reward using confidence estimated from the knowledge policy:
% \begin{equation}
% \mbox{\small$\displaystyle
%  \begin{cases}
%  r^r_t =\mathbb{I}(\tau) \cdot [r_t+\lambda(\gamma\Psi(h^k_{t+1})-\Psi(h^k_t)) ]& \sigma_t \neq \texttt{terminate}\\
%  r^k_t=\mathbb{I}(\tau) \cdot r_t &  \sigma_t= \texttt{terminate}
% \end{cases}
% $}
% \label{eq:shaped-reward}
% \end{equation}
\begin{equation}
\mbox{\small$\displaystyle
r^r_t =\mathbb{I}(\tau) \cdot [r_t+\lambda(\gamma\Psi(h^k_t)-\Psi(h^k_{t-1}))]
$}
\label{eq:shaped-reward}
\end{equation}
where $\Psi(h_t^k)$ denotes the confidence estimate at knowledge state $h_t^k$, $\gamma$ is the discount factor, $\lambda$ controls the shaping strength. The format-validity indicator $\mathbb{I}(\tau)$ equals one for a format-valid trajectory and zero otherwise.
This shaping term rewards retrieval actions that increase the knowledge policy's confidence after incorporating new evidence.

To estimate $\Psi(h_t^k)$, we perform $M$ rollouts from the knowledge policy conditioned on $h_t^k$ and compute confidence using self-consistency voting over sampled answers. This provides a Monte Carlo estimate of whether the current evidence supports stable answer generation. We discuss the choice of $\Psi(\cdot)$ in Appendix E.
% A cheaper approximation samples $M$ immediate answers from the current state without additional rollout, reducing computation at the cost of accuracy.

\paragraph{Role-Specific Policy Optimization.}
Motivated by recent evidence \cite{2025-colm-searchR1,2026-arxiv-agenticUQ} that critic-based RL \cite{2025-nips-dapo} can provide more stable optimization than critic-free alternatives in agentic retrieval settings, we optimize \ourmethod using PPO \cite{2017-arxiv-ppo}. Although both policies are optimized using PPO, they receive
different rewards. The retrieval policy is optimized using the
confidence-shaped reward $r_t^r$ in Eq. \eqref{eq:shaped-reward}. In contrast, the knowledge policy receives only the exact-match outcome reward:
\begin{equation}
r_t^k =
\begin{cases}
\mathbb{I}(\tau) \cdot \operatorname{EM}(a_t,y^*),
& \sigma_t=\texttt{terminate},\\
0,
& \sigma_t \neq \texttt{terminate}
\end{cases}
\label{eq:rk}
\end{equation}

For each policy $j\in\{r,k\}$, we maximize the clipped PPO
objective \cite{2017-arxiv-ppo}:
\begin{equation}
J_{\mathrm{PPO}}^j(\theta^j)
=
\mathbb{E}_t
\left[
\min\left(
\rho_t^j A_t^j,
\operatorname{clip}(\rho_t^j,1-\epsilon,1+\epsilon)A_t^j
\right)
\right],
\end{equation}
where $\rho_t^j$ is the importance ratio. The retrieval
advantage $A_t^r$ is computed from the shaped retrieval return,
whereas the knowledge advantage $A_t^k$ is computed from the
exact-match return in Eq. \eqref{eq:rk}.

We train two role-specific critics: $V_{\phi^r}(h_t^r)$ estimates the shaped retrieval return, while $V_{\phi^k}(h_t^k)$ estimates the exact-match return under the current evidence state. Their objectives are
\begin{equation}
\mathcal{L}_{\mathrm{critic}}
=
\mathbb{E}_t
\left[
\left(V_{\phi^r}(h_t^r)-G_t^r\right)^2
+
\left(V_{\phi^k}(h_t^k)-G_t^k\right)^2
\right],
\end{equation}
where $G_t^r$ and $G_t^k$ are the reward-to-go computed from
$r_t^r$ and $r_t^k$, respectively.

% Both policies are optimized with the PPO objective:
% \begin{equation}
% \mbox{\small$\displaystyle
%     \mathcal{L}_{\text{PPO}}(\theta) = \mathbb{E}
% \left[
% \min
% \left(
% \rho_t(\theta) A_t,
% \text{clip}(\rho_t(\theta),1-\epsilon,1+\epsilon) A_t
% \right)
% \right],
% $}
% \end{equation}
% where $\rho_t(\theta)$ is the PPO importance ratio and $A_t$ is the advantage estimate computed using the shaped reward $r'_t$. The parameters $\theta^r$ and $\theta^k$ are optimized over $h^r$ and $h^k$, respectively. Note that only the generated-answer tokens within $h^k$ contribute to the loss, while the remaining context tokens are masked out.

% Since turn-level optimization primarily concerns retrieval decisions, we train a main critic $V_{\phi^r}(h_t^r)$ conditioned on the retrieval-policy history and an auxiliary knowledge critic $V_{\phi^k}(h_t^k)$ conditioned on knowledge-policy histories. They follow the optimization as:
% \begin{equation}
% \mbox{\small$\displaystyle
% \mathcal{L}_{\text{Critic}}=\left(
% V_{\phi}(h_t)-G_t
% \right)^2,
% $}
% \end{equation}
% where $G_t$ denotes the reward-to-go at step $t$. Prompting details are provided in Appendix H.
\section{Experiments}

\subsection{Experimental Setup}

\paragraph{Datasets \& Metrics} We conduct our experiments on four multi-hop QA datasets: HotpotQA \cite{2018-emnlp-hotpotqa}, 2WikiMultiHopQA (2Wiki) \cite{2020-coling-2wiki}, MuSiQue \cite{2022-tacl-musique}, and Bamboogle \cite{2023-emnlp_findings-bamboogle}. While the main experiments and ablation studies are conducted on the full test sets, other analysis results are reported on a smaller development set, constructed by randomly sampling 150 instances from each of the four datasets separately.

\paragraph{Baselines} We compare with prompt-based methods and training-based methods.  (1) Prompt-based methods: vanilla generation, RAG \cite{2020-nips-vanillaRAG}, IRCoT \cite{2023-acl-IRCOT}, Search-O1 \cite{2025-emnlp-searcho1} and our proposed Disentangled Interaction Policy. (2) Training-based methods: Search-R1 \cite{2025-colm-searchR1}, DeepResearcher \cite{2025-emnlp-deepresearcher}, StepSearch \cite{2025-emnlp-stepsearch}, GiGPO \cite{2025-nips-GIGPO}. Except for Search-R1, which uses outcome-level rewards, the latter three methods use process-level rewards. We report average single-rollout performance rather than self-consistency voting, so that the comparison reflects the expected quality of one sampled trajectory.

\paragraph{Implementation Details} Following prior work \cite{2025-emnlp-stepsearch}, we perform lightweight supervised fine-tuning on format-valid trajectories to initialize basic tool-use capabilities before the two training stages. The main analysis experiments are conducted on the development set using Qwen-2.5-7B-Instruct. Results of other models are in Appendix B. For retrieval, we use the 2018 Wikipedia dump as the document corpus and E5 as the retriever, retrieving $3$ document chunks at each turn following baseline methods \cite{2025-colm-searchR1,2025-emnlp-stepsearch,2025-nips-GIGPO}. The discount factor $\gamma$ is set to 0.8, and the shaping strength $\lambda$ is set to 1 empirically so that the scale of the shaping term is comparable to that of the base reward. For the LLM implementation, $\theta^k$ and $\theta^r$ share a frozen backbone with separate trainable LoRA adapters. The rollout quantity $M$ is 16 for accurate $\Psi(\cdot)$ estimation following prior work \cite{2026-nips-MCTSprm,2026-aaai-ragUeRefusal}. More details are in Appendix A.

\begin{figure}[t!]
  \centering
  \includegraphics[width=\linewidth,keepaspectratio]{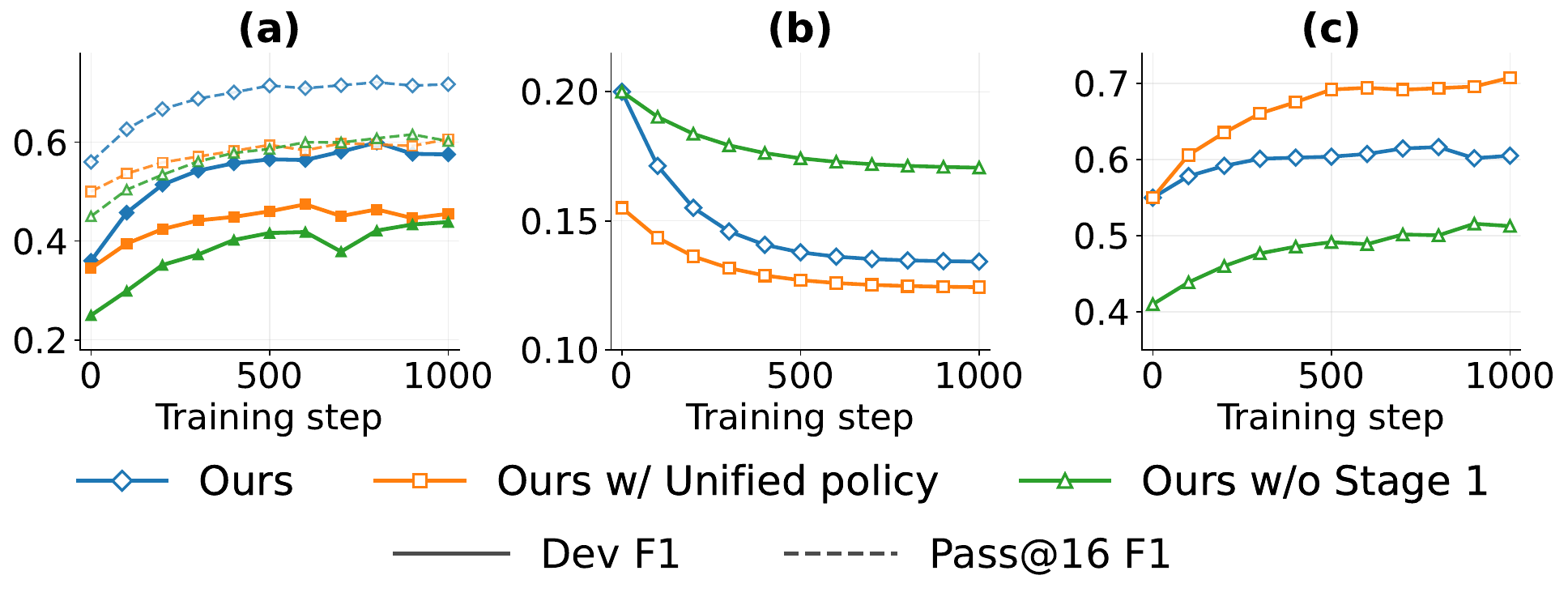}
  \caption{Training dynamics of ablated variants: (a) Dev F1 and Pass@16 F1, (b) their gap $\Delta=\text{Pass@16 F1}-\text{F1}$, and (c) average confidence $\Psi$ over training steps. The disentangled policy converges faster without inflating confidence.}
  \label{fig: ablation dynamics}
\end{figure}

\begin{table}[t]
  \centering
  \label{tab:ablation}
  \small
  \setlength{\tabcolsep}{4pt}
  \begin{tabular}{@{}llcccc@{}}
    \toprule
    \multirow{2}{*}{\makecell[l]{Training\\Stage}} & \multirow{2}{*}{Method}
    & \multicolumn{2}{c}{2Wiki}
    & \multicolumn{2}{c}{MuSiQue} \\
    \cmidrule(lr){3-4} \cmidrule(lr){5-6}
    & & EM & F1 & EM & F1 \\
    \midrule
    Stage 2 & Ours & 43.2 & 52.5 & 25.3 & 34.9 \\
            & Ours w/o Stage 1 & 35.1 & 44.9 & 19.9 & 29.4 \\
            & \makecell[c] {Ours w unified policy}	& 39.9 & 48.2	& 19.8 & 30.6 \\
            & EM as ORM & 40.3 & 48.8 & 20.5 & 31.2 \\
            & $\Psi$ as PRM & 12.6 & 18.2 & 4.7 & 9.1 \\
    \midrule
    Stage 1 & Trajectory level & 31.3 & 42.9 & 15.2 & 22.5 \\
            & Step level & 38.1 & 46.1 & 17.6 & 29.0 \\
    \midrule
    None & Disentangled policy & 28.4 & 34.2 & 13.4 & 17.5 \\
    % \midrule
    % None & Disentangled policy & 27.4 & 31.5 & 7.8 & 13.5 \\
    \bottomrule
  \end{tabular}
  \caption{Ablation study on 2Wiki and MuSiQue. We isolate the contributions of the two-stage pipeline, the disentangled policy, and confidence-based reward shaping.}
\end{table}

\subsection{Overall Performance}

The overall performance is shown in Table~\ref{tab: main}, from which we draw three observations.
(1) \textit{Complex prompting does not guarantee better performance.} On MuSiQue and HotpotQA, the basic RAG baseline surpasses multi-turn approaches such as IRCoT and Search-O1, and on 2Wiki direct generation is already strong, consistent with prior findings \cite{2025-acl-dynamicRAGUe} that LLMs hold sufficient parametric knowledge for some questions; multi-turn retrieval can instead accumulate intermediate errors.
(2) \textit{The Disentangled Policy is effective even without training.} Simply prompting the model with our Disentangled Policy yields clear gains: decoupling retrieval interaction from answer generation lowers prompt-design burden and lets the model explore more diverse solution paths, remaining competitive with several training-based baselines on HotpotQA and 2Wiki where parametric knowledge is relatively strong.
(3) \textit{Our full method shows strong performance and generalization.} \ourmethod performs consistently well with competitive results on the harder 2Wiki and MuSiQue.

Since different models may learn retriever-specific characteristics during training, we further conduct a cross-retriever evaluation.
As shown in Table~\ref{tab:cross-retriever}, we find that both our method and the prior Search-R1 approach experience performance degradation when BM25 is used as the test-time retriever. Although the performance drop of our method is slightly larger than that of Search-R1, our method still achieves better overall performance under the BM25 setting.

\subsection{Ablation study}
We ablate the two-stage pipeline, the disentangled policy, and confidence-based reward shaping.
(1) \textit{two-stage training.} Progressively adding the two stages consistently improves performance. In Stage 1, step-level DPO outperforms trajectory-level DPO, indicating that turn-wise branching provides more precise supervision for multi-turn retrieval. Comparing the full model with \emph{Ours w/o Stage 1} shows that applying Stage 2 alone yields only limited gains (though still above Search-R1), underscoring the role of Stage 1 in building a strong interaction policy before RL. Training dynamics are shown in Figure~\ref{fig: ablation dynamics}.
(2) \textit{Disentangled policy.} The Unified policy that merges answer generation into the retrieval branch improves over the baseline but trails the disentangled policy, confirming that decoupling retrieval interaction from answer reasoning reduces interference between functional objectives.
(3) \textit{Confidence-based reward shaping.} Among reward variants on the Stage 1 model, directly optimizing confidence as a reward ($\Psi$ as PRM) causes unstable training and a large drop, whereas using confidence to \emph{shape} retrieval gives the best results. Confidence is better suited as a shaping signal than as a direct objective.

% Analysis of retrieval policy. \emph{Inter-rollout diversity} is the average similarity (measured with ROUGE-L) among subqueries across trajectories (lower means more diverse); \emph{query sim.} is the cosine similarity between sub-queries and the original question (higher means more relevant). \ourmethod balances diversity and relevance, yielding the highest Pass@16 F1.

\begin{table}[t]
  \centering
  \scalebox{0.9}{
  \small
  \setlength{\tabcolsep}{3.5pt}
  \begin{tabular}{@{}cccccc@{}}
    \toprule
    \makecell{Train\\policy}
    &  \makecell{Test\\policy}
    & \makecell{Inter-rollout\\Sim.}
    & \makecell{Query\\Sim.}
    & F1
    & \makecell{Pass@\allowbreak 16\\F1} \\
    \midrule
    \ourmethod    & \ourmethod            & 0.39 & 0.64 & 58.4 & 71.8 \\
    unified & unified         & 0.53 & 0.75 & 47.3 & 59.7 \\
    -    & \ourmethod            & 0.24 & 0.52 & 28.2 & 52.4 \\
    -    & unified         & 0.47 & 0.71 & 25.0 & 45.1 \\
    -    & Plan-and-Solve & 0.88 & 0.81 & 22.8 & 28.3 \\
    \bottomrule
  \end{tabular}
  }
\caption{
  Analysis of retrieval policy. \emph{Inter-rollout sim.} denotes the average ROUGE-L similarity among subqueries across trajectories, and \emph{query sim.} denotes cosine similarity to the original question. \ourmethod achieves the best Pass@\allowbreak 16 F1.
  }
    \label{tab:disentangled_policy_capacity}
\end{table}

\begin{figure}[t]
  \centering
  \includegraphics[width=\linewidth,keepaspectratio]{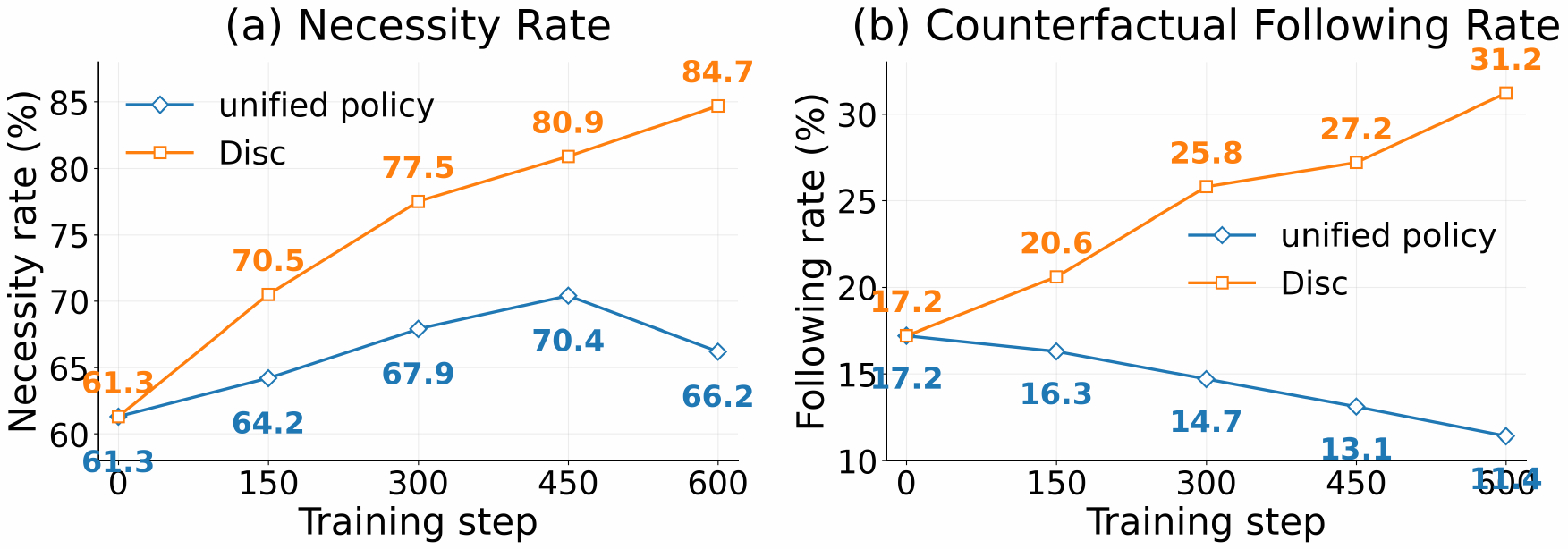}
  \caption{Evidence intervention experiments under the unified and disentangled policies, showing how the model’s reliance on parametric and retrieved knowledge changes during training.}
  \label{fig: evidence editing}
\end{figure}

\subsection{Further Analysis}
\label{sec:Futher analysis}
\paragraph{Analysis of the knowledge utilization.} 
Existing studies have rarely examined whether models genuinely utilize the retrieved knowledge. To investigate this question, we conduct two complementary experiments. We focus on queries that the model answers correctly throughout training. (1) First, we conduct an \textbf{evidence-knockout experiment}. Specifically, we remove the evidence retrieved at each search turn individually and evaluate whether the model can still answer the question correctly. If removing the evidence causes the model to produce an incorrect answer, we consider that the evidence necessary for solving the question. We define the proportion of such cases as the \textbf{Necessity Rate}. (2) Second, we conduct a \textbf{counterfactual editing experiment}. For the evidence identified as necessary, we counterfactually edit the facts that are directly relevant to the original question and examine whether the model’s answer changes accordingly to reflect the edited facts. We define the proportion of answers that follow the counterfactually edited evidence as the \textbf{Counterfactual Following Rate}. Results are shown in Figure \ref{fig: evidence editing}. As training progresses, the Necessity Rate of the unified policy increases more slowly than that of the disentangled policy. This may suggest that our method achieves more effective retrieval, or alternatively, that the unified policy relies more heavily on its parametric knowledge. We further examine the Counterfactual Following Rate. The rate of the unified policy decreases during training, while that of our method increases. These results indicate that our method encourages the model to genuinely ground its answers in externally retrieved knowledge.

\paragraph{Analysis of the retrieval policy.} 
We examine the retrieval policy via two metrics in Table~\ref{tab:disentangled_policy_capacity}: \emph{inter-rollout similarity} (average pairwise best-aligned ROUGE-L between subqueries; lower is more diverse) and \emph{query relevance} (cosine similarity between each subquery and the original question; higher is more relevant). The initial Plan-and-Solve strategy \cite{2024-www-searchInchain,2025-emnlp-stepsearch} is low-diversity with subqueries among different trajectories. After training, the unified policy attains the highest relevance but at a large cost in diversity, while the \ourmethod policy keeps a better relevance-exploration balance, avoiding collapse into overly similar retrieval paths. This balance pays off: \ourmethod reaches a substantially higher Pass@16 F1, showing that controlled rather than indiscriminate, diversity raises the upper-bound performance under multiple rollouts. The training dynamics (Figure~\ref{fig: ablation dynamics}) corroborate this: \ourmethod converges faster, makes better use of $\Delta$, and improves retrieval without inflating self-confidence, whereas the Unified policy reduces diversity more aggressively; without Stage 1 the confidence stays low and convergence slows, confirming Stage 1 turns diverse exploration into effective task-solving.

% \begin{figure}[t]
%   \centering
%   \includegraphics[width=\linewidth,keepaspectratio]{pics/rlir_training_dynamics.pdf}
%   \caption{Training dynamics of RLIR: directly optimizing confidence (RLIR) collapses, while confidence shaping with RLVR stays stable and surpasses the exact-match reward.}
%   \label{fig: rlir dynamics}
% \end{figure}

\paragraph{Analysis of reward design.}
Compared with RLIR, which directly optimizes confidence, our method uses confidence only to shape the outcome-based reward. This design does not require confidence to be perfectly calibrated: the shaping signal relies primarily on relative confidence changes between consecutive knowledge states, rather than interpreting confidence as an absolute probability of correctness. As long as these local changes provide a meaningful proxy for evidence gain, they can guide retrieval exploration, while the outcome reward anchors optimization to task correctness. Detailed results are provided in Appendix E.

% Building on the Stage 2 model, we further compare against RLIR, which trains entirely on confidence. Purely confidence-based training is unstable: directly optimizing self-confidence makes it rise rapidly and eventually drives uncontrolled optimization and degraded performance. In contrast, our confidence-based \emph{shaping} combined with RLVR keeps confidence in a controlled range and even surpasses the exact-match reward, as shaping provides a finer-grained signal that steers exploration toward subqueries with potential knowledge gain rather than mere confidence maximization. Detailed dynamics are in Appendix E.3.
% Figure~\ref{fig: rlir dynamics}.

% \begin{figure}[t]
%   \centering
%   \includegraphics[width=\linewidth,keepaspectratio]{pics/disc_Unified_dist.pdf}
%   \caption{Distribution of knowledge-critic values for the Disentangled vs.\ Unified policy. The disentangled critic better separates correct from false answers.}
%   \label{fig: disc_Unified_dist}
%   \vspace{-3mm}
% \end{figure}

\begin{table}[t]
  \centering
  \footnotesize
  \setlength{\tabcolsep}{3pt}
  \renewcommand{\arraystretch}{0.95}
  \begin{tabular}{llrrr}
    \toprule
    Test policy & Refusal method & F1 & \makecell{F1 on\\answered} & \makecell{Refusal\\ratio} \\
    \midrule
    \ourmethod    & policy verbal    & 58.4 & 71.6          & 34.2 \\
    unified & policy verbal    & 47.3 & 57.8          & 38.7 \\
    \ourmethod    & critic threshold & 61.7 & \textbf{79.5} & 30.3 \\
    unified & critic threshold & 48.1 & 60.3          & 44.4 \\
    \bottomrule
  \end{tabular}
  \caption{Refusal performance. Verbal allows the knowledge policy to generate unsure directly. For critic threshold, verbal refusal is disabled: It is rejected only when the knowledge-policy critic value falls below a development-set threshold.}
  \label{tab:refusal_eval}
\end{table}

\paragraph{Analysis of computation cost.}
Although our method requires two inference pathways, the additional computational overhead remains acceptable. In particular, the knowledge policy only needs to produce an answer conditioned on the retrieved evidence. Therefore, autoregressive decoding is limited to the answer and any necessary reasoning. Our framework is agnostic to the specific confidence estimator. A reliable single-pass estimator could replace the current Monte Carlo estimation of $\Psi(\cdot)$, substantially reducing the training cost. We provide a further training and inference cost analysis in Appendix C.

\subsection{Critic Model as Knowledge State Estimator}
\label{sec:critic estimator}
Although estimating $\Psi(\cdot)$ requires multiple rollouts, the knowledge-policy critic $V_{\phi^k}(h^k_t)$, trained to predict the evidence-conditioned exact-match return, provides an efficient knowledge-state estimate at inference time. It better discriminates reliable from unreliable generations than its unified-policy counterpart. Replacing answers with unsure when the critic value falls below a development-set threshold improves both overall F1 and F1 on answered questions (Table~\ref{tab:refusal_eval}); further discussion is provided in Appendix F.

\section{Conclusion}
We introduced \ourmethod, a disentangled agentic retrieval framework that separates retrieval interaction from knowledge-conditioned reasoning. By using the knowledge policy's confidence gain as a potential-inspired shaping signal, \ourmethod guides retrieval toward evidence-enriching subqueries without directly maximizing confidence. Experiments show consistent gains over unified and reward-variant baselines. The auxiliary knowledge critic further provides a reusable knowledge-state estimator for refusal, offering a practical by-product of the disentangled design.

\section*{Acknowledgments}
The authors thank all the reviewers for their suggestions and comments. This work is supported by National Natural Science Foundation of China (No.U21B2009). It is also supported by scholarship under the State Scholarship Fund and a visiting to Singapore Management University organized by the China Scholarship Council (CSC).

\bibliography{aaai2027}


\end{document}